\documentclass[aip,jcp,reprint,amsmath,amssymb,superscriptaddress,showpacs,longbibliography]{revtex4-2}
\usepackage{xcolor}
\usepackage{amsmath} 
\usepackage{graphicx}
\usepackage{comment}
\usepackage{braket}
\usepackage{tikz}
\usepackage[ruled, lined, linesnumbered]{algorithm2e}
\usepackage[pdftex]{hyperref}
\hypersetup{colorlinks = true, urlcolor = blue, linkcolor = blue, citecolor = blue}

\begin{document}

\title{Spectral regularized density matrix downfolding: one-band model for the hydrogen chain} 
\author{Sonali Joshi}
\affiliation{University of Illinois at Urbana-Champaign} 
\author{Yueqing Chang}
\affiliation{Center for Computational Quantum Physics, Flatiron Institute, New York, NY 10010} 
\author{Lucas K. Wagner}
\affiliation{University of Illinois at Urbana-Champaign} 
\begin{abstract}
A natural way to derive an effective model Hamiltonian from first principles is to fit its spectrum to that of a high-accuracy \textit{ab initio} calculation.
However, matching energies alone is ill-posed: the loss surface is rough, and the optimal model can have the wrong ground state.
We present spectral regularized density matrix downfolding (SR-DMD), which separates the problem into a mapping between \textit{ab initio} and model eigenstates, guided by state descriptors, and a loss function that penalizes spurious low-energy model states.
Because the mapping preserves inner products, the model descriptors are renormalized relative to their \textit{ab initio} counterparts, and this renormalization depends on the model form.
For the hydrogen chain, SR-DMD gives one-band Hubbard and extended Hubbard models that reproduce the spin and charge excitations of complete active space configuration interaction calculations much more accurately than models from density matrix downfolding or density functional theory with the constrained random phase approximation.
Because SR-DMD finds accurate models of a given form, it separates the error of the model form from the error of the downfolding procedure.
For the hydrogen chain, this shows that a one-band model describes the low-energy physics far more accurately than conventional downfolding suggests.
\end{abstract}
\maketitle

\section{Introduction}

Effective low-energy models are a fundamental part of how we understand materials.
For many correlated materials, the low-energy physics is dominated by a few orbitals near the Fermi level and can be described by an effective Hamiltonian on a much smaller Hilbert space~\cite{imada_electronic_2010, aryasetiawan_downfolding_2022}. 
Historically, these Hamiltonians have been constructed phenomenologically by checking their predictions against experiments~\cite{emery_model_1987, banerjee_kitaev_2016}. 
However, phenomenological construction of Hamiltonians has many limitations including overfitting and lack of an ability to predict the behavior of new materials, motivating the use of \textit{ab initio} calculations to derive low-energy models instead.

The problem of downfolding, or obtaining low-energy models, from \textit{ab initio} has been considered by many authors. 
The most direct approach is to project the \textit{ab initio} Hamiltonian onto a chosen set of orbitals, either mean-field bands or natural orbitals of a correlated calculation~\cite{purwanto_frozen_2013, ma_quantum_2015, eskridge_local_2019, jiang_projection_downfolding_2023, lange_downfolding_2026}.
However, such a method truncates the high energy physics (i.e., ignoring renormalization) and converges slowly.
High energy effects can be included by transforming the \textit{ab initio} Hamiltonian itself, as in canonical transformation~\cite{white_canonical_2002, yanai_canonical_2006, yanai_canonical_2007, neuscamman_review_2010}, coupled-cluster downfolding~\cite{bauman_ducc_2019, bauman_ducc_2022}, similarity transformation~\cite{boys_transcorrelated_1969, cohen_similarity_2019, dobrautz_transcorrelated_2024}, for example.
The renormalization can also be computed diagrammatically, by computing the screened Coulomb interaction within the constrained random phase approximation (DFT+cRPA)~\cite{aryasetiawan_crpa_2004, aryasetiawan_downfolding_2022} or beyond~\cite{rosner_wannier_2015, vanloon_crpa_2021, scott_rigorous_2024, profe_exact_downfolding_2026}, including self-consistent schemes such as $GW$+EDMFT~\cite{sun_gwedmft_2002, biermann_gwedmft_2003, yeh_gwedmft_2026}, or through propagators evaluated with stochastic $GW$~\cite{romanova_dynamical_2023, canestraight_efficient_2024, canestraight_renormalization_2025}.
While these methods have been successful, they suffer from approximations that are difficult to control.\cite{shinaoka_accuracy_2015, honerkamp_limitations_2018, vanloon_crpa_2021, muechler_dftcrpa_challenges_2022, chang_downfolding_2024, kleiner_benchmark_2025}

A different route that is promising for strongly correlated systems is to fit the model directly to the energies and observables of correlated wave functions~\cite{changlani_density-matrix_2015, zheng_real_2018, yueqing-rdmd-2024, desousa_noneigenstate_2025, desousa_orbital_2026,sawaya_hchain_coulomb_2022}.
Methods such as quantum Monte Carlo (QMC), selected configuration interaction, and density matrix renormalization group (DMRG) can now provide benchmark-quality solutions of \textit{ab initio} Hamiltonians in terms of their ground state properties, but only for systems of up to a few tens of electrons~\cite{motta_hchain_2017, motta_ground-state_2020, williams_direct_2020}.
Because the dominant couplings in such a model are short-ranged in real space~\cite{kohn_nearsightedness_1996, prodan_nearsightedness_2005}, one expects these couplings (the short-range $t$'s and $U$'s in a localized basis) to converge quickly with system size, so they can be determined from calculations on small simulation cells.
The model can then be solved on much larger length scales using methods such as dynamical mean-field theory~\cite{georges_dynamical_1996, aryasetiawan_downfolding_2022}, DMRG~\cite{white_dmrg_1992}, and QMC~\cite{leblanc_solutions_2015, zheng_stripe_2017, qin_absence_2020}, which greatly reduces the cost of approaching the thermodynamic limit.
Matching the many-body spectrum alone is not sufficient: states with similar energies need not have similar character, so a model can reproduce the \textit{ab initio} energies with states of the wrong character.
Our earlier work on density matrix downfolding (DMD)~\cite{changlani_density-matrix_2015, zheng_real_2018} fit the model to the energies and descriptors of the \textit{ab initio} states.  
Our follow-up work on renormalized density matrix downfolding (R-DMD)~\cite{yueqing-rdmd-2024} pointed out that DMD does not always produce accurate models and proposed a solution by matching states by their character and minimizing the error in the eigenvalue energy.
However, as written, R-DMD relied on the simplicity of the Heisenberg model to reliably match the eigenstates.


In this manuscript, we extend the R-DMD framework to be much more general. 
It includes cases in which the \textit{ab initio} calculation provides only part of the model's spectrum, and when the model space can generate very diverse sets of eigenstates that depend on the model parameters. 
We call this method spectral regularized density matrix downfolding (SR-DMD).
We match states by their energies and descriptors, and penalize unmapped model states that intrude into the low-energy window.
These constraints regularize the fitting process, resulting in smooth loss surfaces that can be minimized.
We apply SR-DMD to the hydrogen chain in the intermediate coupling regime, fitting one-band models of several forms to accurate \textit{ab initio} spectra across several atomic spacings.
We find that we can reliably find one-band models with errors of approximately 0.15 eV with respect to the \text{ab initio} data that also vary smoothly with the interatomic spacing, compared to errors of around 0.72 eV for DFT+cRPA.
Because SR-DMD finds close to the best model of a given form, we can separate the errors from the model Hamiltonian form and the errors from the downfolding procedure.

\section{Theory}

\subsection{General considerations}
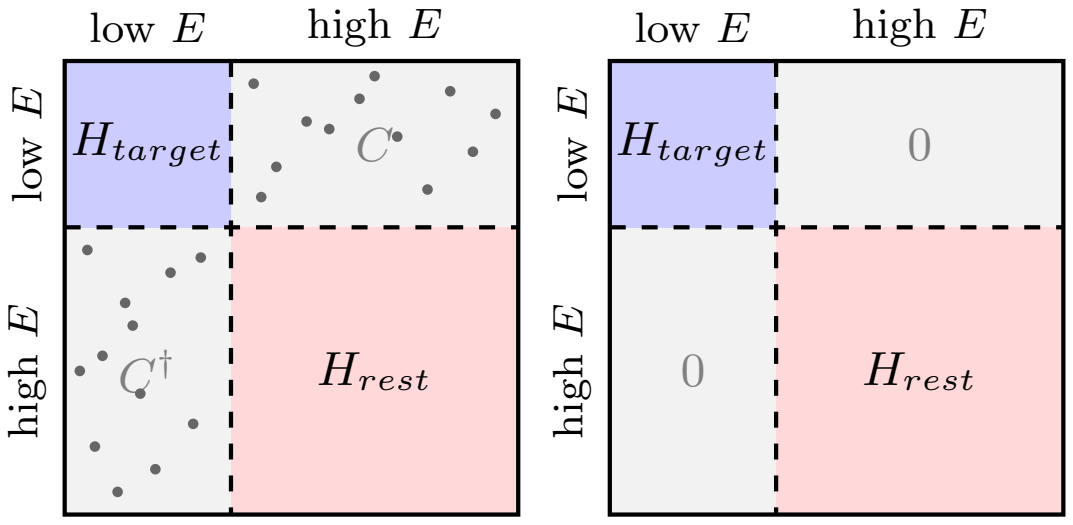
\begin{figure}
\centering
\begin{tikzpicture}[scale=0.5]
  \def\N{6}
  \def\n{2.2}
  \fill[gray!10] (0,-\n) rectangle (\n,-\N);
  \fill[gray!10] (\n,0) rectangle (\N,-\n);
  \fill[blue!20] (0,0) rectangle (\n,-\n);
  \fill[red!15] (\n,-\n) rectangle (\N,-\N);
  \draw[thick] (0,0) rectangle (\N,-\N);
  \draw[thick,dashed] (\n,0) -- (\n,-\N);
  \draw[thick,dashed] (0,-\n) -- (\N,-\n);
  \node at ({0.5*\n},{-0.5*\n}) {$H_{target}$};
  \node at ({0.5*(\n+\N)},{-0.5*(\n+\N)}) {$H_{rest}$};
  \node[gray] at ({0.5*(\n+\N)},{-0.5*\n}) {$C$};
  \node[gray] at ({0.5*\n},{-0.5*(\n+\N)}) {$C^\dagger$};
  \foreach \x/\y in {
    2.5/-0.3, 3.2/-0.8, 2.8/-1.4, 3.9/-0.5,
    4.4/-1.0, 5.1/-0.4, 4.8/-1.7, 3.5/-0.9,
    5.4/-1.2, 2.6/-1.8, 4.1/-0.2, 5.7/-0.7} {
    \fill[black!60] (\x,\y) circle (0.07);
  }
  \foreach \x/\y in {
    0.3/-2.5, 0.8/-3.2, 1.4/-2.8, 0.5/-3.9,
    1.0/-4.4, 0.4/-5.1, 1.7/-4.8, 0.9/-3.5,
    1.2/-5.4, 1.8/-2.6, 0.2/-4.1, 0.7/-5.7} {
    \fill[black!60] (\x,\y) circle (0.07);
  }
  \node[font=\footnotesize] at ({0.5*\n}, 0.45) {low $E$};
  \node[font=\footnotesize] at ({0.5*(\n+\N)}, 0.45) {high $E$};
  \node[font=\footnotesize, rotate=90] at (-0.5,{-0.5*\n}) {low $E$};
  \node[font=\footnotesize, rotate=90] at (-0.5,{-0.5*(\n+\N)}) {high $E$};
\end{tikzpicture}
\begin{tikzpicture}[scale=0.5]
  \def\N{6}
  \def\n{2.2}
  \fill[gray!10] (0,-\n) rectangle (\n,-\N);
  \fill[gray!10] (\n,0) rectangle (\N,-\n);
  \fill[blue!20] (0,0) rectangle (\n,-\n);
  \fill[red!15] (\n,-\n) rectangle (\N,-\N);
  \draw[thick] (0,0) rectangle (\N,-\N);
  \draw[thick,dashed] (\n,0) -- (\n,-\N);
  \draw[thick,dashed] (0,-\n) -- (\N,-\n);
  \node at ({0.5*\n},{-0.5*\n}) {$H_{target}$};
  \node at ({0.5*(\n+\N)},{-0.5*(\n+\N)}) {$H_{rest}$};
  \node[gray] at ({0.5*(\n+\N)},{-0.5*\n}) {$0$};
  \node[gray] at ({0.5*\n},{-0.5*(\n+\N)}) {$0$};
  \node[font=\footnotesize] at ({0.5*\n}, 0.45) {low $E$};
  \node[font=\footnotesize] at ({0.5*(\n+\N)}, 0.45) {high $E$};
  \node[font=\footnotesize, rotate=90] at (-0.5,{-0.5*\n}) {low $E$};
  \node[font=\footnotesize, rotate=90] at (-0.5,{-0.5*(\n+\N)}) {high $E$};
\end{tikzpicture}

\caption{Schematic of the Hamiltonian in a basis separating low- and high-energy degrees of freedom. 
In SR-DMD we focus on the right panel where $C=0$ due to an accurate solution of the underlying Hamiltonian. }
\label{fig:matrix_schematic}
\end{figure}

First, assume that we have partitioned the \textit{ab initio} Hamiltonian (an operator on Hilbert space $\mathcal{H}$) into block-diagonal form as shown schematically in Fig.~\ref{fig:matrix_schematic}.
Typically this will be done by finding the lowest $N_{ai}$ eigenstates, but the algorithm only requires that the low-energy space contain all states of the relevant character below some energy $E_{\textrm{max}}$.
One ``axis of systematic improvement'' is how well this has been done; that is, how close $C$ is to zero.
Call $\ket{\Psi_i}$ any wave function in the low-energy subspace.

Now consider a reduced Hilbert space $\tilde{\mathcal{H}}$. 
Define a map $f$ between $\mathcal{H}$ and $\tilde{\mathcal{H}}$, and define $\ket{\tilde{\Psi}_i} = f[\ket{\Psi_i}]$, whose domain is the low-energy \textit{ab initio} data.
Assume $f$ conserves inner products; that is, 
\begin{equation}
    \langle \tilde{\Psi}_i |  \tilde{\Psi}_j \rangle = \langle \Psi_i | \Psi_j \rangle. 
\end{equation}
Assume $f$ to also be invertible, so that $\ket{\Psi_i} = f^{-1}[\ket{\tilde{\Psi}_i}]$. 
Then we say that an effective Hamiltonian $\tilde{H}$ reproduces the dynamics of $H$ if
\begin{equation}
    \langle \tilde{\Psi}_i | \tilde{H} | \tilde{\Psi}_j \rangle  = \langle \Psi_i | H| \Psi_j \rangle,
    \label{eqn:matching}
\end{equation}
for every $\ket{\tilde{\Psi}_i} \in \tilde{\mathcal{H}}$.

The second axis of improvement is the choice of $\tilde{\mathcal{H}}$, $\tilde{H}$, and $f$.
A useful coarse-graining will rarely satisfy Eq.~\ref{eqn:matching} exactly, but all three can be optimized to improve the model.

\subsection{Practical implementation}
\label{practical_implementation}

We consider the case in which we have accurate energy eigenstates $\{\ket{\Phi_i}\}$ with energies $E_i$, $i = 0, \dots, N_{ai}-1$.
In the basis of these eigenstates, the \textit{ab initio} Hamiltonian is diagonal:
\begin{equation}
 H = \sum_i \ket{\Phi_i} E_i \bra{\Phi_i}.
\end{equation}
For a given effective Hamiltonian $\tilde{H}(m)$ with parameters $m$, we diagonalize it to determine the lowest $N_m \geq N_{ai}$ eigenstates $\ket{\tilde{\Phi}_j}$ with energies $\tilde{E}_j$.
All model quantities depend on $m$; we leave this dependence implicit.
We determine $f$ by constructing a mapping $j(i)$, which maps eigenstates onto eigenstates.
This choice guarantees that the off-diagonal matrix elements in Eq.~\ref{eqn:matching} vanish on both sides, at the cost of having to re-diagonalize the effective Hamiltonian at every optimization step.
The method then has three ingredients: descriptors that characterize each state (Sec.~\ref{sec:descriptors}), a mapping $j(i)$ given the model parameters (Sec.~\ref{sec:mapping}), and a loss function for the model parameters given the mapping (Sec.~\ref{sec:loss}).

\subsubsection{State descriptors}
\label{sec:descriptors}

Energies alone do not identify a state; states with similar energies need not have similar character.
We therefore characterize each state $\ket{\Phi}$ by a set of descriptors $d_k[\Phi] = \braket{\Phi | \hat{d}_k | \Phi}$, which are expectation values of operators defined in both $\mathcal{H}$ and $\tilde{\mathcal{H}}$.
A natural choice is the set of operators that appear in $\tilde{H}$.
For the one-band models of the hydrogen chain considered here, we use the double occupancy
\begin{equation}
 d_U[\Phi] = \sum_i \langle \Phi | \hat{n}_{i\uparrow} \hat{n}_{i\downarrow} | \Phi \rangle,
\end{equation}
and the hopping
\begin{equation}
 d_t[\Phi] = \sum_{i,\sigma} \langle \Phi | \hat{c}_{i,\sigma}^\dagger \hat{c}^{}_{i+1,\sigma} + \hat{c}_{i+1, \sigma }^\dagger \hat{c}^{}_{i,\sigma} | \Phi \rangle,
\end{equation}
evaluated for the \textit{ab initio} states in the intrinsic atomic orbital (IAO) basis (Sec.~\ref{sec:abinitio_data_generation}) and for the model states in the site basis.

\subsubsection{Mapping between \textit{ab initio} and model states}
\label{sec:mapping}

If one only cares about reproducing the \textit{ab initio} spectrum, the mapping $j(i)$, which defines $f$, is arbitrary.
We define the cost of assigning \textit{ab initio} state $i$ to model state $j$ in terms of an energy cost and a descriptor cost,
\begin{equation}
  \epsilon_E(i,j) = \frac{(E_i - \tilde{E}_j)^2}{2\sigma_E^2}, \qquad
  \epsilon_d(i,j) = \sum_k \frac{(d_{k,i} - \tilde{d}_{k,j})^2}{2\sigma_{d_k}^2},
\end{equation}
where $\sigma_E^2$ and $\sigma_{d_k}^2$ are the variances of $E_i$ and $d_{k,i}$ over the \textit{ab initio} states.
Since $N_m \geq N_{ai}$, some model states are left unmapped.
An unmapped model state below the highest \textit{ab initio} energy $E_{\textrm{max}}$ is an intruder: since the \textit{ab initio} data contains all 1s-like states below $E_{\textrm{max}}$, such a model state has no \textit{ab initio} counterpart.
We assign it the cost 
\begin{equation}
  \epsilon_I(j) = \frac{\max(0, E_{\textrm{max}} - \tilde{E}_j)^2}{2\sigma_E^2}.
\end{equation}
We then pad the \textit{ab initio} states with $N_m - N_{ai}$ placeholder states, which stand for the unmapped model states, and define the $N_m \times N_m$ cost matrix
\begin{equation}
  M_{ij} =
  \begin{cases}
    (1-w)\,\epsilon_E(i,j) + w\,\epsilon_d(i,j), & i < N_{ai}, \\
    \lambda\, \epsilon_I(j), & N_{ai} \le i < N_{m}.
  \end{cases}
\end{equation}
The $w=0$ limit matches based only on the total energy, while $w=1$ matches based only on the descriptors of the state.
We compute $j(i)$ by solving the linear sum assignment problem
\begin{equation}
  j(i) = \operatorname*{arg\,min}_{j(i)} \sum_{i} M_{i\,j(i)},
  \label{eqn:mapping}
\end{equation}
using the Jonker-Volgenant algorithm~\cite{crouse_assignment_2016}.

The model descriptors need not equal the \textit{ab initio} descriptors; they are used only to match states.
In general, a map cannot preserve inner products, the spectrum, and expectation values at the same time (Supp.~A; see also Ref.~\cite{vanvoorhis_downfolding_2025}).
We refer to this difference as descriptor renormalization, in the sense of an effective operator~\cite{bloch_effective_1958, descloizeaux_effective_1960}: the model descriptor $\tilde{d}_k$ corresponds to an \textit{ab initio} operator that differs from $\hat{d}_k$ by the effect of the degrees of freedom that were integrated out.
No renormalization group flow is implied.
SR-DMD fits the spectrum with an inner-product-preserving $f$ and uses the descriptors to regularize the fit, hence the name.

\subsubsection{Loss function}
\label{sec:loss}

Given a mapping $j(i)$ and model parameters $m$, there are several terms that one might wish to minimize.
The total energy loss
\begin{equation}
  L_{\text{TE}}  = \sum_{i < N_{ai}} ( E_i - \tilde{E}_{j(i)})^2
  \label{eqn:loss_TE}
\end{equation}
is an obvious objective function.
However, it does not penalize intruder states, so we also consider
\begin{equation}
  L_{\text{intruder}} = \sum_{N_{ai} \le i < N_m} \epsilon_I(j(i)),
\end{equation}
which sums over the unmapped model states.
Finally, we also consider the excitation loss
\begin{equation}
  L_x = \sum_{i < N_{ai}} (E_{x,i} -\tilde{E}_{x,j(i)} )^2,
\end{equation}
where $E_{x,i} = E_i - E_0$ is the excitation energy for \textit{ab initio} state $i$, and $\tilde{E}_{x, j(i)} = \tilde{E}_{j(i)} - \tilde{E}_{0}$ is the excitation energy for model state $j(i)$. 
If $L_{\text{TE}}=0$ then $L_x=0$, but for imperfect models the two compete.
In most applications, a model that describes excitation energies is preferred.
Our total loss function is thus
\begin{equation}
  L_{\text{tot}} = (1-w_x) L_{\text{TE}} + w_x L_x + \lambda L_{\text{intruder}},
  \label{eqn:loss}
\end{equation}
where $w_x$ allows one to prioritize the excitation energies versus the total energies, and $\lambda$ is the intruder state penalty.
The descriptor weight $w$ enters only through the mapping.
The steps are summarized in Alg.~\ref{alg:lossfunc}.

\SetKwComment{Comment}{/* }{ */}
\begin{algorithm}
\caption{SR-DMD} \label{alg:lossfunc}
\KwIn{\textit{ab initio} energies $\{E_i\}$ and descriptors $\{d_{k,i}\}$; model Hamiltonian $\tilde{H}(m)$; hyperparameters $w, \lambda, w_x$; initial parameters $m_0$}
\KwOut{model parameters $m$; mapping $j(i)$}
$m \leftarrow m_0$\;
\Repeat{$L_{\text{tot}}$ is converged}{
  Diagonalize $\tilde{H}(m)$ $\rightarrow$ $\{\tilde{E}_j\}$, $\{\tilde{d}_{k,j}\}$\;
  Solve Eq.~\ref{eqn:mapping} $\rightarrow$ $j(i)$\;
  Evaluate $L_{\text{tot}}$ (Eq.~\ref{eqn:loss})\;
  Update $m$ with the optimizer\;
}
\Comment*[l]{For resampling, restrict $i$ to a random 80\% of the \textit{ab initio} states.}
\end{algorithm}

\section{Computational Details}

\subsection{\textit{Ab initio} data generation }
\label{sec:abinitio_data_generation}

To obtain reference data for spectral fitting, we find accurate solutions to the electronic \textit{ab initio} Hamiltonian within the Born-Oppenheimer approximation and an effective core potential.
The Hamiltonian is defined as
\begin{align}
H = &
- \frac{1}{2}  \sum_i^{N_v}\nabla_i^2 
+\sum_i^{N_v} \sum_A^M \left[ V_{pp}^A(r_{iA}) - \frac{Q_A}{r_{iA}}\right]\notag \\  
& + \sum_{j>i}^{N_v} \frac{1}{r_{ij}} 
+\sum_{B>A}^{M} \frac{Q_A Q_B}{r_{AB}},
\label{eqn:se_bo_ecp}
\end{align}
where $N_v$ is the number of valence electrons, $M$ the number of nuclei, $Q_A = Z_A - N_{c,A}$ the charge of nucleus $A$ with atomic number $Z_A$ screened by its $N_{c,A}$ core electrons, $V_{pp}^A$ the pseudopotential, and $r_{iA}$, $r_{ij}$, $r_{AB}$ the electron-nucleus, electron-electron, and nucleus-nucleus distances.
We examined hydrogen chains of $N = \{4, 6, 8\}$ atoms under periodic boundary conditions.
Each chain was studied at uniform atomic spacings of 3.2, 3.6, 4.0, 4.4, and 4.8 Bohr.

We employed restricted Hartree-Fock (RHF) and complete active space configuration interaction (CASCI) from the PySCF~\cite{qiming_pyscf_2015,qiming_pyscf_2018,qiming_pyscf_2020} package. 
We used a correlation-consistent effective core potential (ccECP) in conjunction with a correlation-consistent polarized valence triple-zeta (cc-pVTZ) basis set, which includes up to atomic 3d orbitals.
Transverse to the chain a vacuum padding of 100 Bohr was used to minimize chain-chain interactions. 
To provide symmetry-unbroken molecular orbitals in the $S_z=0$ sector, RHF was performed with a Fermi-Dirac smearing of 0.01\,Ha.
Using these orbitals, we computed the lowest $N_{\Psi}$ CASCI(2$N$, ($N$/2, $N$/2)) eigenstates of each $N$-atom chain. 
The CASCI multi-Slater wave function takes the form
\begin{equation}
 \ket{\Phi_i} = \sum_k c_{i,k} \ket{D^{\uparrow}_k} \ket{D^{\downarrow}_k},
\end{equation}
where $D_k^{\uparrow}$ and $D_k^{\downarrow}$ are the spin determinants in the RHF molecular orbital basis and $c_{i,k}$ are the determinant coefficients.
Fig.~S1 shows the convergence of the 4-atom CASCI spectrum with active space size (4, 8, and 12 orbitals).
Within the 8.5 eV window, the 8-orbital energies agree with the 12-orbital energies to within 0.5 eV at every atomic spacing.
The number of states $N_{\Psi}$ was set to 100, 100, and 150 for the $N = \{4, 6, 8\}$ systems, respectively, which covers 1s-like spin excitations and low-energy charge excitations as seen in Fig.~S4.

For each eigenstate, the one- and two-body reduced density matrices (RDMs) were calculated and subsequently rotated into the IAO basis~\cite{knizia_iao_2013}, from which we computed the descriptors.
We kept the CASCI eigenstates with more than 91\% occupancy in the 1s-like orbitals (Fig.~S2).
This criterion keeps charge excitations, whose doubly occupied orbitals are expanded, but excludes excitations into the 2s manifold. This state selection includes all relevant low-energy states needed to describe a one-band Hubbard model. 
We then kept the states with excitation energies below 8.5 eV, the window for which the Hubbard parameters vary smoothly with atomic spacing (Fig.~S3).
These low-energy 1s-like states are used in the SR-DMD and DMD downfolding procedures.

\subsection{DFT+cRPA Extended Hubbard parameters}
For comparison, we computed extended Hubbard parameters with density functional theory (DFT) and the constrained random phase approximation (cRPA).
We computed Kohn-Sham densities with spin-unpolarized DFT in Quantum ESPRESSO~\cite{giannozzi_qe_2009, giannozzi_qe_2017} employing the Perdew–Burke–Ernzerhof (PBE) functional~\cite{pbe_functional}.
We used a ccECP~\cite{abdulgani_ccecp_2018} as the pseudopotential.
The hydrogen chains are separated in the transverse directions with a vacuum padding of 50 Bohr to suppress interactions between periodic images.
A Fermi-Dirac smearing of 0.01 Ry was used.
A plane-wave basis with a wave function cutoff of 60 Ry and a charge density cutoff of 200 Ry was used.
The lowest 150 bands were calculated.
The 4-, 6-, and 8-atom chains correspond to 2$\times$1$\times$1, 3$\times$1$\times$1, and 4$\times$1$\times$1 k-point grids on a 2-atom cell.

To obtain a localized active space, pw2wannier90 and Wannier90~\cite{mostofi_wannier90_2008, pizzi_wannier90_2020} were employed to construct 1s-like maximally localized Wannier orbitals~\cite{marzari_mlwf_1997, marzari_mlwf_2012} at each atomic site.
We take $t$ as the nearest-neighbor element of the Wannier hopping matrix.

Screened interactions were calculated with RESPACK~\cite{nakamura_respack_2021} with Wannier orbitals from wan2respack~\cite{kurita_wan2respack_2023}.
The dielectric function was computed with a plane-wave cutoff of 6 Ry and a Green's function broadening of 0.01 eV.
The extended Hubbard model includes all static ($\omega=0$) screened density-density interactions.

\subsection{DMD Hubbard+$V_1$ parameters}

We obtain DMD parameters~\cite{zheng_real_2018} from a least-squares fit of
\begin{equation}
    E_{\text{eff}}[\Phi_n] = \varepsilon_0 + t\,d_t[\Phi_n] + U d_U[\Phi_n] + V_1 d_{V_1}[\Phi_n]
\end{equation}
to the CASCI energies, where the descriptors are evaluated on the \textit{ab initio} wave functions:
\begin{equation}
 d_{V_1}[\Phi] = \sum_i \langle \Phi | \hat{n}_{i} \hat{n}_{i+1} | \Phi \rangle, \qquad \hat{n}_i = \sum_\sigma \hat{n}_{i,\sigma}.
\end{equation}
The fit was done with ordinary least squares in statsmodels~\cite{seabold_statsmodels_2010}.

\subsection{Solving and optimizing the effective model}

The most general model we consider is the extended Hubbard model,
\begin{align}
	\hat{H}_{\text{ExtHub}} = & \varepsilon_0 + t \sum_{\left<i,j\right>,\alpha} (\hat{c}^{\dagger}_{i,\alpha} \hat{c}^{}_{j, \alpha} + \text{h.c.}) + U \sum_{i} \hat{n}_{i,\uparrow} \hat{n}_{i,\downarrow}\notag\\
	& + \sum_{i<j, \alpha, \beta} V_{ij} \hat{n}_{i,\alpha} \hat{n}_{j,\beta},
\end{align}
where $\varepsilon_0$ is a constant energy shift, $t$ is the energy associated with electron hopping between nearest-neighbor sites, $U$ is the energy associated with double occupancy of a site, and $V_{ij}$ is the energy associated with density-density interactions between sites $i$ and $j$, spanning the length of the hydrogen chain.

DFT+cRPA gives all $V_{ij}$.
For SR-DMD we consider three truncations: the Hubbard model ($V_{ij}=0$), the Hubbard+$V_1$ model, with $V_{ij}=V_1$ for nearest neighbors, and the Hubbard+$V_1$+$V_2$ model, which adds $V_{ij}=V_2$ for next-nearest neighbors.
For DMD we use the Hubbard+$V_1$ model.

We solve for the eigenstates of the effective model with exact diagonalization (ED) implemented in PySCF~\cite{qiming_pyscf_2015, qiming_pyscf_2018, qiming_pyscf_2020}.
The mapping was done using the SciPy implementation of the linear sum assignment~\cite{crouse_assignment_2016, pauli_scipy_2020}.
The loss function was minimized with the Powell algorithm~\cite{powell_1964} in SciPy~\cite{pauli_scipy_2020}.

To estimate the uncertainty of the DMD and SR-DMD models, we resampled the data.
Five models were each optimized on a random 80\% of the CASCI states and evaluated on all CASCI states.

\section{Results} 

Section~\ref{sec:hyperparameters} shows why the intruder and descriptor terms are needed and how the hyperparameters are chosen.
Section~\ref{sec:application} applies SR-DMD to Hubbard, Hubbard+$V_1$, and Hubbard+$V_1$+$V_2$ models of the 4-, 6-, and 8-atom chains, and discusses descriptor renormalization and finite-size effects.
Section~\ref{sec:compare} compares SR-DMD with DMD and DFT+cRPA.

\subsection{Determining hyperparameters of the loss function}
\label{sec:hyperparameters}

\begin{figure*}
	\includegraphics{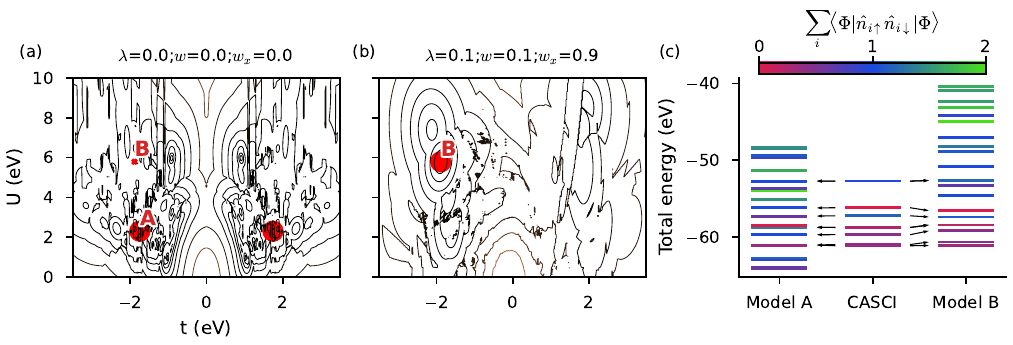}
	\caption{The loss function (Eq.~\ref{eqn:loss}) for a 4-atom hydrogen chain at $r=3.2$ Bohr as a function of $t$ and $U$ for different sets of hyperparameters. $\varepsilon_0$ is optimized for every value of $t$ and $U$. The global minima are indicated with a red dot. (a) Without regularization, a very rugged loss function.  (b) With regularization, the loss function is significantly smoother.
		(c) Comparison between underlying CASCI data and model A (unregularized minimum) and model B (regularized minimum). Model B agrees with the underlying data much better.}
	\label{fig:contour}
\end{figure*}

\begin{figure*}
	\includegraphics{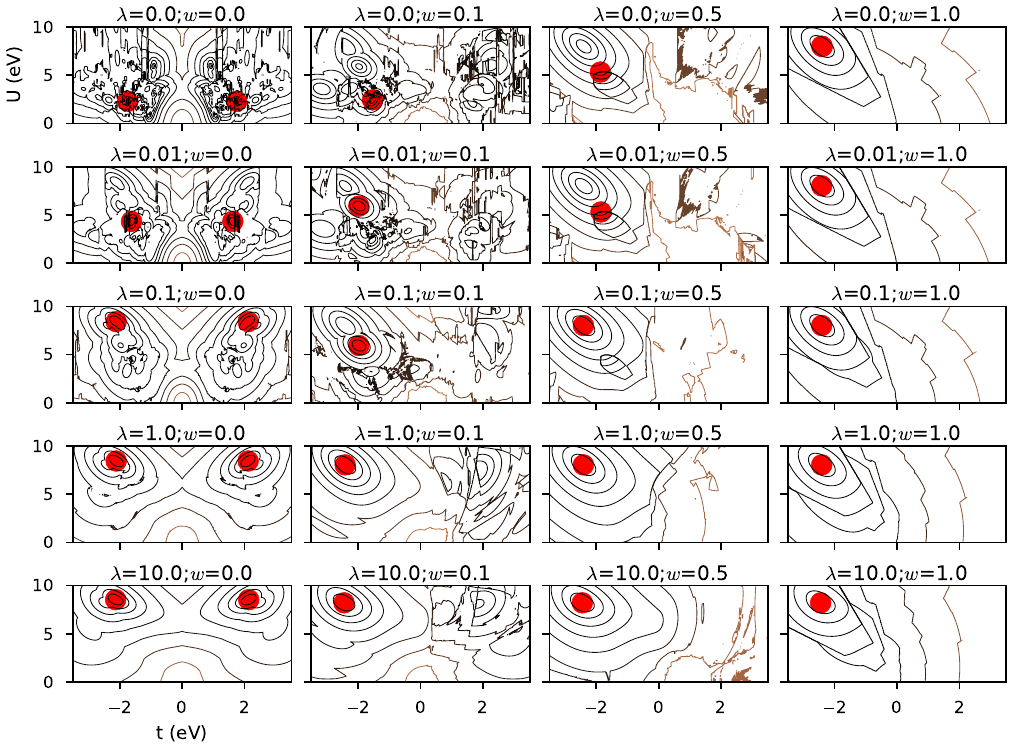}
	\caption{The loss function (Eq.~\ref{eqn:loss}) for a 4-atom hydrogen chain at $r=3.2$ Bohr as a function of $t$ and $U$ for different sets of hyperparameters.
		$\varepsilon_0$ is optimized for every value of $t$ and $U$.
		The global minima are indicated with a red dot.
		The rows from top to bottom are increasing values of $\lambda$ from: 0, 0.01, 0.1, 1, and 10.
		The columns from left to right are increasing values of $w$ from: 0, 0.1, 0.5, and 1.
		The hyperparameter $w_x$ is always set to 0.
	}
	\label{fig:contour_grid}
\end{figure*}

Figure~\ref{fig:contour} shows the loss function for a 4-atom chain at $r=3.2$ Bohr as a function of $t$ and $U$, without (a) and with (b) the intruder and descriptor terms.
We call the two minima model A and model B.
Fig.~\ref{fig:contour}c shows their spectra mapped to the CASCI data and colored by double occupancy.

Model A reproduces the CASCI energies well, but with states from the middle of its spectrum, so its ground state is wrong.
The unmapped model states below them are intruders: they lie in the low-energy window but correspond to no \textit{ab initio} state.
In addition, model A maps some \textit{ab initio} spin excitations onto model charge excitations.
Model A therefore does not describe the low-energy physics.

Figure~\ref{fig:contour_grid} shows the same loss surface on a grid of $\lambda$ and $w$.
The surface becomes smoother as $\lambda$ increases (top to bottom).
In the first column where $w=0$, there are two minima, at $t$ and $-t$.
On the even-membered ring, the transformation $\hat{c}_{i\sigma} \to (-1)^i \hat{c}_{i\sigma}$ changes the sign of $t$ and leaves the spectrum unchanged, so the energy terms of the loss cannot distinguish the two.
Any nonzero $w$ selects one of the two (left to right).
The loss surface is smoothest at $w=1$, where states are matched by descriptors alone, and it has a single minimum even without the intruder penalty.
We nonetheless use a small $w$, so that the mapping is driven mainly by the energies, as discussed below.

The intruder penalty $\lambda$ has the larger effect on the smoothness of the loss.
It is large whenever low-energy model states, such as the ground state of model A, are unmapped.
Since a model should above all describe the low-energy states, we choose $\lambda$ large enough that no low-energy model states are unmapped.
Larger $\lambda$ gives a smoother surface.

The descriptor weight $w$ controls how much descriptor renormalization is allowed, by penalizing mappings between states with very different descriptors.
For this example, the descriptor weight selects the sign of $t$ through the $t$ descriptor, which changes sign under this transformation, and prevents the optimizer from mapping magnetic states onto non-magnetic states via the double occupancy descriptor.
We set $w$ small enough that it does not degrade the model, allowing as much renormalization as possible without changing the character of the states.

The excitation weight $w_x$ sets the trade-off between excitation energies, which are more relevant physically, and total energies.
As shown in Supp.~F, changing $w_x$ does not significantly change the loss surface.
The better a model is, the less important $w_x$ is; however, we find it helpful, and set it based on a compromise between the total energy and excitation energy errors.

\begin{figure}
	\includegraphics{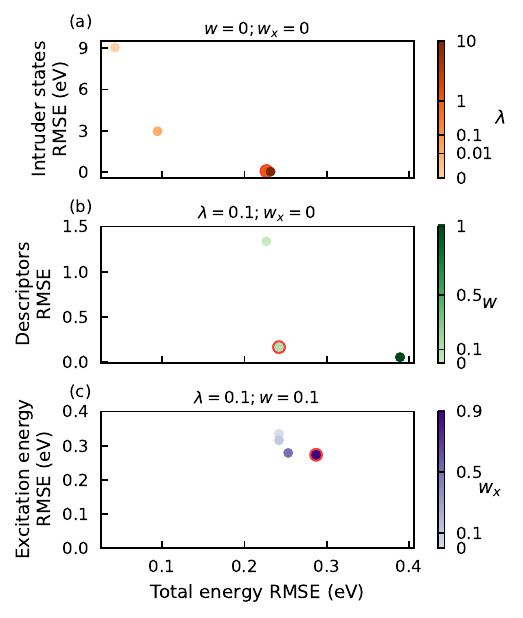}
	\caption{Trade-off between loss terms for the SR-DMD Hubbard model for the 4-atom hydrogen chain at $r=3.2$ Bohr.
    Each point is the model at the global minimum of the loss for one hyperparameter value in Eq.~\ref{eqn:loss} and Eq.~\ref{eqn:mapping}.
    The chosen hyperparameter value is highlighted with a red outline.
	(a) Pareto front between the square root of $L_{\text{TE}}$ and $L_{\text{intruder}}$, starting from only $L_{\text{TE}}$ and incorporating an intruder state penalty with $L_{\text{intruder}}$. 
	(b) Pareto front starting from the chosen hyperparameter of (a) incorporating a descriptor cost $\epsilon_{d}$. 
	(c) Pareto front starting from the ``knee'' of (b) incorporating excitation energy loss $L_{x}$.}
	\label{fig:pareto}
\end{figure}

In Fig.~\ref{fig:pareto}, we show Pareto plots for each hyperparameter. 
Each point is a model optimized at one hyperparameter value, and together they trace the Pareto front between two loss terms.
We choose the value at the knee, where neither term can be reduced much without increasing the other.
In Fig.~\ref{fig:pareto}a, we show the trade-off between intruder states in an optimized model and total energy root mean squared error (RMSE) controlled by varying $\lambda$ while $w$ and $w_x$ are fixed at 0.
Increasing the value of $\lambda$ decreases the intruder loss, $L_{\text{intruder}}$, at the cost of increasing $L_{\text{TE}}$.
In Fig.~\ref{fig:pareto}b, we show how varying $w$ with a fixed $\lambda$ chosen from the ``knee'' of Fig.~\ref{fig:pareto}a and $w_x=0$ results in a compromise of reducing $\epsilon_d$ and increasing $L_{\text{TE}}$.
Similarly Fig.~\ref{fig:pareto}c shows how varying $w_x$ with a fixed $\lambda$ and $w$ chosen from the ``knee'' of a and b results in a compromise of reducing $L_x$ and increasing $L_{\text{TE}}$.

For the intruder penalty $\lambda$, we choose $\lambda=0.1$, which allows for a few unmapped states at the very top of the spectrum while maintaining a high quality model with small total energy errors. 
For the descriptor weight, we choose $w=0.1$, which allows a small change in the physical properties (i.e., descriptor renormalization) without affecting the model quality. 
Finally, for the excitation weighting, we find that the Pareto plot does not have the typical ``knee''; instead low error in the excitation energy is compatible with low error in the total energy, so we weight the excitation energy strongly at 0.9. 

This method has three hyperparameters, but each can be set at the knee of a Pareto front, as in other multiobjective optimization problems.
For the hydrogen chain, $\lambda$ and $w$ remove the same unphysical models; in other problems, a small $w$ may be needed to prevent an incorrect ground state.
The Pareto fronts for other atomic spacings are shown in Supp.~G.
We use $\lambda=0.1$, $w=0.1$, and $w_x=0.9$ for all models below.

\subsection{SR-DMD one-band models for the hydrogen chain}
\label{sec:application}

\begin{figure}
  	\includegraphics{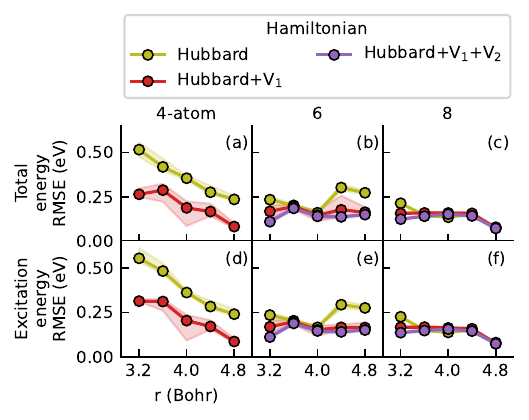}
  	\caption{The quality of SR-DMD optimized Hubbard, Hubbard+$V_1$, and Hubbard+$V_1$+$V_2$ models for the hydrogen chain as a function of atomic spacing.
  	The columns show the 4, 6 and 8-atom systems.
  	The rows show quality measured with the total energy RMSE and the excitation energy RMSE over the 8.5 eV window.}
  \label{fig:application}
\end{figure}

We now apply SR-DMD to the 4-, 6-, and 8-atom chains with the hyperparameters chosen above.
We look at three model Hamiltonian forms, starting with a Hubbard Hamiltonian and adding the longer-range density-density $V_1$ and $V_2$ terms.
We show how the descriptor renormalization varies across eigenstates.
We also look at how the model parameters change with system size.

In Fig.~\ref{fig:application} we use SR-DMD to optimize three model Hamiltonian forms, a Hubbard, a Hubbard+$V_1$, and a Hubbard+$V_1$+$V_2$ model, across system size and atomic spacing.
Going down the rows, we show the RMSE of total energies compared to CASCI data and the RMSE of excitation energies compared to CASCI data. 
The shading of the SR-DMD points is the range of the 5 resampled models. 

The total energy error decreases with system size (Fig.~\ref{fig:application}a-c) for all model forms, most strongly for the Hubbard model.
In addition to the total energy error decreasing with system size, the uncertainty of the error also decreases.
The excitation energy error has all the trends of the total energy error.
As the uncertainty decreases in Fig.~\ref{fig:application}c and ~\ref{fig:application}f, the total energy error and excitation energy error approach each other, which would be true for a good model.

The decrease in uncertainty going from the 4-atom system to the 8-atom system likely has to do with the amount of data available.
In the 4-atom system there are only about 10 \textit{ab initio} states in the low-energy cutoff; for the 6-atom system, there are about 30 states available; and for the 8-atom system, there are around 100 states available.
The weighting toward excitation energies via $L_x$ may be needed to deal with the uncertainty for small data scenarios, but is less necessary for the larger system sizes.

All models show the same trend over atomic spacing for total energy and excitation energy RMSE for every system size.
For the 4- and 6-atom chains, the Hubbard+$V_1$ models have lower RMSE than the Hubbard model.
The Hubbard+$V_1$+$V_2$ models have a similar RMSE to the Hubbard+$V_1$ models.
All three models have a similar energy RMSE for the 8-atom chain except at $r=3.2$ Bohr.

\subsubsection{Descriptor renormalization}

\begin{figure*}
	\includegraphics{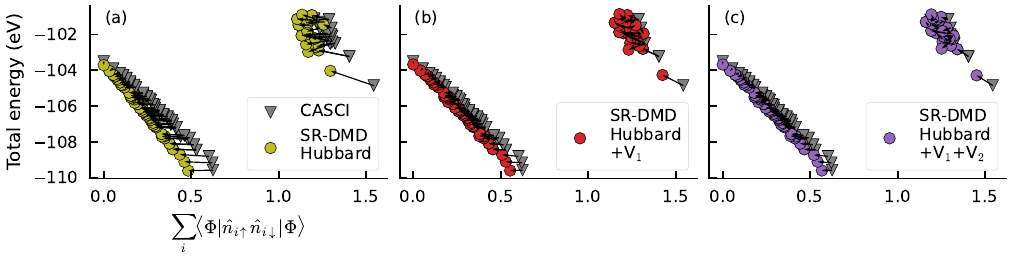}
	\caption{Renormalization of the double occupancy descriptor, shown by the spectra and mapping.
	Eigenstates from CASCI and one of the SR-DMD optimized models for the 8-atom hydrogen chain at an atomic spacing of 3.6 Bohr are shown.
    (a) Hubbard model states. (b) Hubbard+$V_1$ model states. (c) Hubbard+$V_1$+$V_2$ model states.
	Each eigenstate has its total energy plotted against double occupancy of the sites, $d_U[\Phi]$.
	Black arrows show the mapping $f$ from $\Phi$ to $\tilde{\Phi}$, showing the renormalization of the double occupancy of each state.}
	\label{fig:absorption}
\end{figure*}

As discussed in Sec.~\ref{practical_implementation}, an inner-product-preserving map generally cannot preserve the wave function properties.
The renormalization has two sources: the reduction to a smaller Hilbert space and the restriction to a few model terms.
All descriptors are renormalized; here we focus on the double occupancy.

In Fig.~\ref{fig:absorption}, we show the renormalization of the double occupancy descriptor, $d_U$, in the SR-DMD-optimized models from the CASCI data at an atomic spacing of $r=3.6$ Bohr.
Each state is plotted at its total energy and its mapping, $f$, is indicated by a black arrow.
The renormalization of the double occupancy is shown by the horizontal portion of each arrow.
The total energy error is shown by the vertical portion of the arrow.
A perfect model would then have completely horizontal arrows.
The lowest energy state for both the model and CASCI data is the antiferromagnetic state, which has a large renormalization of the double occupancy.
Among the spin states, the renormalization is largest at low energy and vanishes for the highest, ferromagnetic state, which has $d_t = d_U = 0$ in both descriptions.
States with $d_U > 1$ are charge excitations; the lowest of these has the largest renormalization and the largest energy error.

The descriptor renormalization due to the limited number of model terms can be seen by expanding the model to include more density-density terms.
The Hubbard+$V_1$ model needs less renormalization than the Hubbard model for both spin and charge excitations, and the Hubbard+$V_1$+$V_2$ model slightly less again.
The models place the highest spin state at 5.90, 5.93, and 5.92 eV, compared with 6.07 eV in CASCI, and the lowest charge excitation at 5.58, 5.34, and 5.32 eV, compared with 4.73 eV.
The excitation energy RMSE of the Hubbard, Hubbard+$V_1$ , and Hubbard+$V_1$+$V_2$ models are similar, at 0.148, 0.161, and 0.148 eV, respectively.

Because the mapping allows the descriptors to be renormalized, SR-DMD finds accurate models even at small atomic spacing, where downfolding is harder.
The required renormalization differs strongly between the antiferromagnetic ground state, the ferromagnetic state, and the lowest charge excitation.
Because the renormalization differs between model forms, so does the optimal mapping $f$.
To obtain the highest accuracy model, the mapping therefore cannot be fixed before the model form is chosen; it must be optimized together with the parameters of the final model.

\subsubsection{Finite-size parameter scaling}

\begin{figure}
  	\includegraphics{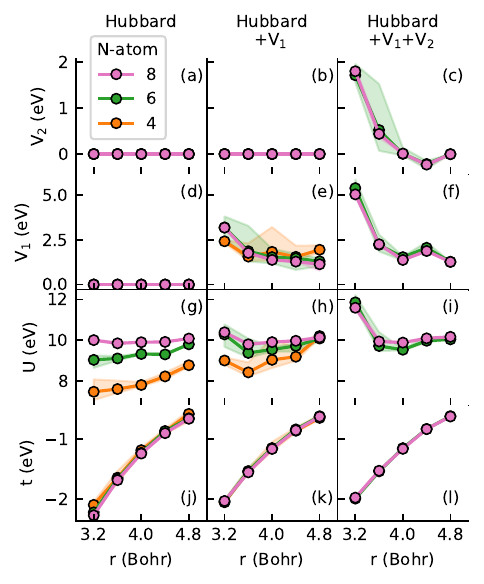}
  	\caption{The finite-size scaling of parameters of SR-DMD optimized effective models for the hydrogen chain as a function of atomic spacing.
  	The columns show the Hubbard, Hubbard+$V_1$, and Hubbard+$V_1$+$V_2$ models.
  	The rows show the different model parameters $V_2$, $V_1$, $U$, and $t$.
    The shaded regions represent the range of the 5 resampled models.
    }
  \label{fig:finitesize}
\end{figure}

Figure ~\ref{fig:finitesize} shows the SR-DMD parameters of the three model forms for each system size.
The parameters vary smoothly with atomic spacing and follow similar trends for all system sizes, which indicates that the hyperparameters regularize the optimization.
The parameter uncertainty decreases as the system size increases.

Adding $V_2$ makes the density-density parameters less well determined.
For the 8-atom chain, the Hubbard+$V_1$ and Hubbard+$V_1$+$V_2$ models have similar parameters except at two atomic spacings.
At $r=3.2$ Bohr, the Hubbard+$V_1$+$V_2$ model has a large $V_2$ and larger $U$ and $V_1$ than the Hubbard+$V_1$ model (Fig.~\ref{fig:finitesize}c, f, and i), and at $r=4.4$ Bohr it has a negative $V_2$ and a larger $V_1$.
These differences reflect nearly flat directions of the loss among the density-density terms.
For example, at fixed electron number a uniform interaction on all pairs of sites is equivalent to a constant minus the same interaction times the double occupancy (Sec.~\ref{sec:compare}), so raising $U$, $V_1$, and $V_2$ together changes only the longer-range terms that the model omits.
Since the extra parameter also gives little improvement in the total energy RMSE for the 8-atom chain, there is little benefit to including $V_2$.

The two-body parameters depend most on system size.
The hopping $t$ hardly changes with system size (Fig.~\ref{fig:finitesize}j-l), with the largest changes in the Hubbard model.
The $U$ parameter changes significantly in Fig.~\ref{fig:finitesize}g, by around 2 eV between the 4-atom and 8-atom chains for the Hubbard model.
Comparatively, Fig.~\ref{fig:finitesize}h shows that in the Hubbard+$V_1$ model at long atomic spacing there is almost no finite-size scaling of $U$, and at shorter atomic spacing there is less finite scaling of $U$ than the Hubbard model.
Fig.~\ref{fig:finitesize}i shows that the finite-size scaling of $U$ in the Hubbard+$V_1$+$V_2$ is similar to the Hubbard+$V_1$.
Similarly Fig.~\ref{fig:finitesize}e and f show that the finite-size scaling of $V_1$ is similar in these two models as well.
Finally, Fig.~\ref{fig:finitesize}c shows that the finite-size scaling of $V_2$ is very small in the Hubbard+$V_1$+$V_2$ model.

The finite-size changes in $U$ are smaller in the Hubbard+$V_1$ and Hubbard+$V_1$+$V_2$ models than in the Hubbard model.
The finite-size effects arise from the fact that the SR-DMD $U$ is much closer in definition to what is commonly referred to as $U^*$~\cite{schuler_effective_coulomb_2013}, an effective $U$ which incorporates long-range Coulomb interactions.
A Hubbard model fit at the target system size is about as accurate as a Hubbard+$V_1$ model, but its $U$ does not transfer to other sizes.
Separating the interaction into a local $U$ and a $V_1$ that carries the longer-range Coulomb effects gives parameters that change less with system size.

\subsection{Evaluation of Hubbard+$V_1$ models computed by SR-DMD, DMD, and DFT+cRPA}
\label{sec:compare}

\begin{figure}
	\includegraphics{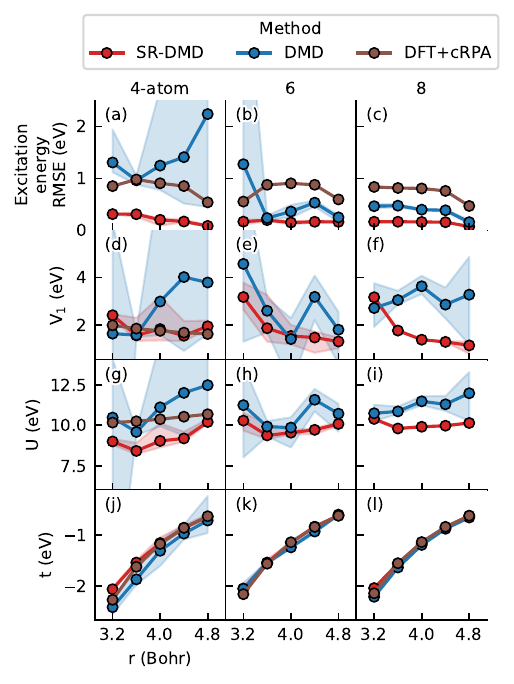}
	\caption{
	The quality and parameters of Hubbard+$V_1$ and extended Hubbard models from different methods for the hydrogen chain as a function of atomic spacing.
	The columns show the 4, 6 and 8-atom systems.
	The rows show quality measured with the excitation energy RMSE and the $V_1$, $U$, and $t$ parameters.
	For DFT+cRPA, the effective parameters $U'$ and $V_1'$ are shown for the 4-atom chain (see text).}
	\label{fig:compare}
\end{figure}

We now compare the SR-DMD Hubbard+$V_1$ models with DMD and DFT+cRPA models, using the CASCI excitation spectra as the reference.
The DMD models are Hubbard+$V_1$ models fit to the same CASCI data as SR-DMD.
The DFT+cRPA models differ from the SR-DMD and DMD models in three ways.
First, DFT+cRPA does not use the CASCI data.
Its parameters are computed from the PBE Kohn-Sham bands and their Wannier orbitals, with the screening evaluated in the random phase approximation from the same bands, so errors in both enter the parameters.
Second, we use the static limit, $\omega=0$, of the screened interaction, which neglects the frequency dependence of the screening.
Third, the DFT+cRPA model includes all density-density terms $V_{ij}$, so its $U$ and $V_1$ are not defined in the same way as in the Hubbard+$V_1$ models.
For the 4-atom chain, the fully extended model can be rewritten exactly in Hubbard+$V_1$ form.
Every pair of sites is either a nearest or next-nearest neighbor, and at fixed electron number a uniform $V_2$ on all pairs is equivalent to a constant plus $-V_2$ times the double occupancy.
The DFT+cRPA model is then a Hubbard+$V_1$ model with $U' = U - V_2$ and $V_1' = V_1 - V_2$, which we show in Fig.~\ref{fig:compare}d and g.
For the 6- and 8-atom chains no such rewriting exists, and we compare only the excitation RMSE.
All three effects are part of how DFT+cRPA obtains the parameters rather than of the one-band model form, so the excitation RMSE measures the error of the procedure.

Figure~\ref{fig:compare} shows the excitation RMSE of the SR-DMD, DMD, and DFT+cRPA models for each system size, together with $t$, $U$, and $V_1$, using $U'$ and $V_1'$ for the 4-atom DFT+cRPA models.
The shading of the SR-DMD and DMD points is the range of the 5 resampled models.

SR-DMD models have the lowest excitation RMSE at every system size (Fig.~\ref{fig:compare}a-c), ranging from around 0.1 to 0.3 eV.
The next lowest excitation RMSE is DFT+cRPA for the 4-atom chain and DMD for the 6- and 8- atom chain, with a few exceptions at individual spacings.
For the 8-atom chain, SR-DMD has the lowest excitation RMSE (about 0.15 eV), two fifths of the DMD error and a fifth of the DFT+cRPA error.
DMD often has a large uncertainty in excitation RMSE for the 4-atom chain that decreases with increasing system size.
Each method's excitation RMSE often decreases at $r=4.8$ Bohr.
Averaging over spacings the SR-DMD and DMD models' excitation RMSE decreases with system size.
Unlike SR-DMD and DMD, the DFT+cRPA excitation error remains in the range of 0.5 to 1 eV for all chains.

The hopping $t$ agrees within tenths of an eV across methods as seen in Fig.~\ref{fig:compare}j-l, with $t$ decreasing in magnitude from about 2.1 to 0.6 eV across atomic spacings.
For the 4-atom chain, SR-DMD and DFT+cRPA give similar $V_1$, but the DFT+cRPA $U'$ is about 0.5-1.8 eV higher as seen in Fig.~\ref{fig:compare}d and g.
The DMD parameters are more uncertain than the SR-DMD parameters. 
Their uncertainty is largest for the 4-atom chain and, as for SR-DMD, shrinks with system size.
For the 6- and 8-atom chains, DMD $V_1$ and $U$ are typically within 2 eV of SR-DMD's parameters (Fig.~\ref{fig:compare}e, f, h, and i).

The DMD and SR-DMD parameters likely share the same sources of uncertainty, but the effect is larger for DMD.
First, the uncertainty overall decreases with system size because more data is available: the 8-atom chain has about 10 times more \textit{ab initio} states than the 4-atom chain.
Second, at fixed electron number a uniform interaction on all pairs of sites is equivalent to a constant minus the same interaction times the double occupancy, so raising $U$ and $V_1$ together changes only the longer-range terms that the model omits.
Consistent with the second source, even for the 8-atom chain the DMD $U$ and $V_1$ uncertainty is up to 3 eV in $U$ and 4 eV in $V_1$, yet the excitation RMSE uncertainty is less than 0.1 eV.

For the 8-atom chain at $r=4.8$ Bohr, all three methods have a lower excitation RMSE, likely because the excitation energies are smaller in the more strongly correlated regime.
DMD Hubbard+$V_1$ models at best are often several tenths of an eV worse than SR-DMD Hubbard+$V_1$ models.
DMD assumes that the model descriptors equal the \textit{ab initio} descriptors, so it does not allow descriptor renormalization, and this approximation is significant even when the underlying \textit{ab initio} data is good.
The DFT+cRPA 4-atom chain parameters are close to the SR-DMD ones, apart from DFT+cRPA's $U'$.
However, DFT+cRPA's excitation error is roughly 3-7 times larger than SR-DMD, so the DFT+cRPA excitation error is sensitive to parameter differences.

\section{Conclusion} 

In our SR-DMD downfolding approach, we construct an effective model from high-accuracy \textit{ab initio} data.
A na\"ive approach to spectral fitting results in many local minima and a rough loss surface. 
In this work, we separated the problem into a mapping, which pairs \textit{ab initio} and model eigenstates, and a loss function.
For the hydrogen chain, we showed that the loss surface can be significantly smoothed by (1) penalizing spurious low-energy ``intruder'' states, and (2) adding descriptors to the mapping. 
The loss function hyperparameters are set via Pareto fronts.

With the hyperparameters chosen, we compared Hubbard, Hubbard+$V_1$, and Hubbard+$V_1$+$V_2$ models.
For the 8-atom chain, all three model forms reproduce the \textit{ab initio} excitations with similar accuracy, an excitation RMSE of 0.15 eV over the 8.5 eV low-energy window.
The model forms differ instead in how their parameters depend on system size.
The Hubbard $U$ changes by about 2 eV between the 4- and 8-atom chains, while $U$ and $V_1$ in the extended models change much less.
This finite-size effect is not present in the \textit{ab initio} calculation or in the one-band description.
It arises from compressing the long-range Coulomb interaction into an on-site $U$, which then plays the role of the effective $U^*$ of Ref.~\cite{schuler_effective_coulomb_2013}.
Because SR-DMD performs this compression as part of the fit, the fitted model inherits any finite-size dependence of the compression.
Including $V_1$ removes most of this dependence, so extended models fit on small cells can be extrapolated to larger systems.

The descriptor renormalization is affected by two steps made in downfolding: the reduction of the Hilbert space and the compression of the Hamiltonian into a few terms.
By comparing Hamiltonians of increasing complexity (and thus less compression), the two steps can be partly separated.
At $r=3.6$ Bohr, the Hubbard model requires a large renormalization of the double occupancy, and adding $V_1$ reduces it (Fig.~\ref{fig:absorption}).
The optimal mapping therefore depends on the model form, so the mapping must be optimized together with the final parameterization.
This is not usually done; for example, DMD evaluates the descriptors on the \textit{ab initio} states, which assumes no renormalization.
The renormalization also differs from state to state: it is large for the antiferromagnetic ground state and the lowest charge excitation, and zero for the ferromagnetic state.
The mapping must therefore allow a state-by-state renormalization.

Physically, the most surprising result is how well a one-band model describes the hydrogen chain.
For the 8-atom chain, a static one-band model limited to two-body density-density interactions reproduces about 100 \textit{ab initio} states, including both spin and charge excitations, with an excitation RMSE of 0.15 eV over the 8.5 eV low-energy window.
Even the Hubbard model reaches this accuracy at fixed system size, with $U$ acting as an effective $U^*$.
Because SR-DMD finds close to the best model of a given form, this RMSE estimates the error intrinsic to the one-band description, separate from the error of the procedure used to obtain the parameters.
The DFT+cRPA models have an excitation RMSE of 0.72 eV, so about 80\% of their error comes from how the parameters are obtained rather than from the one-band form.
The largest remaining error is in the lowest charge excitation, which the models place 0.6 eV or more too high at $r=3.6$ Bohr.
For the hydrogen chain, the one-band picture is more accurate than standard downfolding suggests; the main difficulty is determining its parameters.

\section{Acknowledgements}

SJ acknowledges support from the National Science Foundation under Award No. DGE-1922758, which supported the preliminary development work.
SJ and LKW acknowledge support from the U.S. Department of Energy (DOE), Office of Science, Office of Basic Energy Sciences, Computational Materials Sciences Program, under Award No. DE-SC0020177, which supported SJ in writing and revising the manuscript and performing complete active space configuration interaction calculations, DFT+cRPA calculations, and SR-DMD development work; and LKW in supervising, writing and revising the manuscript, and preparing the figures.
YC acknowledges support from the Flatiron Institute, a division of the Simons Foundation, which supported YC in providing downfolding suggestions and writing and revising the manuscript.
SJ acknowledges computing resources from the Illinois Campus Cluster Program, which supported the complete active space configuration interaction, DFT+cRPA calculations, and SR-DMD model optimization.

\section{Author Contributions}
\textbf{Sonali Joshi} performed all calculations, developed the loss function, and wrote the original manuscript draft.
\textbf{Lucas K. Wagner} conceptualized the project, assisted in data analysis, contributed to the preparation of figures, contributed to writing, revising the manuscript, and supervised the project.
\textbf{Yueqing Chang} initiated the development work, provided the initial \textit{ab initio} data, provided helpful suggestions on the downfolding procedure, and contributed to writing and revising the manuscript.

\section{Declaration of generative AI and AI-assisted technologies in the manuscript preparation process.}
During the preparation of this work, the authors used Claude Opus 5.5 to review the manuscript and code. After using this tool, the authors reviewed and edited the content as needed. The authors take full responsibility for the content of the published article.

\section{Data availability}
Data\cite{srdmd_data2026} is provided at the Materials Data Facility\cite{blaiszikDataEcosystemSupport2019,blaiszikMaterialsDataFacility2016}.

\bibliography{ref.bib}

\appendix
\clearpage
\onecolumngrid
\begin{center}
	\textbf{\large Supplemental Material}
\end{center}

\setcounter{equation}{0}
\setcounter{figure}{0}
\setcounter{table}{0}
\setcounter{page}{1}
\renewcommand{\theequation}{S\arabic{equation}}
\renewcommand{\thefigure}{S\arabic{figure}}
\renewcommand{\thetable}{S\Roman{table}}
\renewcommand{\theHequation}{S\arabic{equation}}
\renewcommand{\theHfigure}{S\arabic{figure}}
\renewcommand{\theHtable}{S\Roman{table}}
\renewcommand{\thepage}{S\arabic{page}}

\section{Counterexample: Hubbard Dimer $\rightarrow$ Heisenberg}
\label{appendix:dimer}

Here we show with a minimal example that a map $f$ can reproduce the \textit{ab initio} spectrum exactly while failing to reproduce the expectation values of other operators.
Take the half-filled two-site Hubbard model as the high energy Hamiltonian,
\begin{equation}
	H = t \sum_{\sigma} \left( \hat{c}^\dagger_{1\sigma} \hat{c}^{}_{2\sigma} + \text{h.c.} \right) + U \sum_{i} \hat{n}_{i\uparrow} \hat{n}_{i\downarrow}.
\end{equation}
We define six basis states at half filling, which are the three triplet states $\ket{T_m}$, the covalent singlet $\ket{C} = (\ket{\uparrow,\downarrow} - \ket{\downarrow,\uparrow})/\sqrt{2}$, and two ionic singlets built from $\ket{\uparrow\downarrow,0}$ and $\ket{0,\uparrow\downarrow}$.
The triplets have $E_T = 0$.
Hopping couples $\ket{C}$ to only one of the ionic singlets, which we call $\ket{I}$, and we choose the phase of $\ket{I}$ so that $\braket{I|H|C} = -2|t|$; the other ionic singlet has energy $U$.
Diagonalizing the $2\times2$ block gives the ground state
\begin{equation}
	\ket{\Phi_S} = \cos\theta \ket{C} + \sin\theta \ket{I}, \qquad \tan 2\theta = \frac{4|t|}{U},
\end{equation}
has energy $E_S = \left(U - \sqrt{U^2 + 16t^2}\right)/2$.
The singlet-triplet gap is
\begin{equation}
	\Delta = E_T - E_S = \frac{\sqrt{U^2 + 16t^2} - U}{2}.
\end{equation}

We take the low-energy space to be $\{\ket{\Phi_S}, \ket{T_m}\}$ and downfold onto two spin-1/2 sites with the Heisenberg model
\begin{equation}
	\tilde{H} = J\, \mathbf{S}_1 \cdot \mathbf{S}_2 + c.
\end{equation}
Let $f$ map $\ket{\Phi_S}$ to the spin singlet $\ket{\tilde{s}}$ and $\ket{T_m}$ to the spin triplet $\ket{\tilde{t}_m}$.
This $f$ maps an orthonormal set onto an orthonormal set, so it preserves inner products and is invertible.
With $J = \Delta$ and $c = -J/4$, Eq.~2 is satisfied exactly for every pair of low-energy states.
Rediagonalizing the Heisenberg model exactly reproduces the lowest eigenstates of the Hubbard Hamiltonian.

The descriptors, however, do not match.
The double occupancy of the Hubbard singlet is
\begin{equation}
	d_U[\Phi_S] = \sin^2\theta = \frac{1}{2}\left(1 - \frac{U}{\sqrt{U^2 + 16t^2}}\right),
\end{equation}
while $d_U = 0$ identically in the spin model.
The same holds for an operator that exists in both Hilbert spaces.
Since $\mathbf{S}_i$ vanishes on an empty or doubly occupied site, $\mathbf{S}_1 \cdot \mathbf{S}_2 \ket{I} = 0$, and
\begin{equation}
	\braket{\Phi_S | \mathbf{S}_1 \cdot \mathbf{S}_2 | \Phi_S} = -\frac{3}{4}\cos^2\theta,
\end{equation}
compared to $-3/4$ for $\ket{\tilde{s}}$.
The triplets give $1/4$ in both models.

No other choice of $f$ fixes this.
Any $f$ that preserves inner products is a unitary map from the four-dimensional low-energy space onto the four-dimensional spin space.
The sum of an operator's expectation values over all four states is therefore independent of $f$: in the spin model it is $\mathrm{Tr}\, \mathbf{S}_1 \cdot \mathbf{S}_2 = 0$.
In the Hubbard model the same sum is
\begin{equation}
	\sum_{i \in \{S, T_m\}} \braket{\Phi_i | \mathbf{S}_1 \cdot \mathbf{S}_2 | \Phi_i} = -\frac{3}{4}\cos^2\theta + \frac{3}{4} = \frac{3}{4}\sin^2\theta,
\end{equation}
which is nonzero for any finite $U/|t|$.
The spectrum is reproduced exactly, but the spin correlation cannot be reproduced in all four states by any map that preserves inner products.
Reproducing the Hubbard spin correlation in the spin model requires the renormalized operator
\begin{equation}
	f\, \mathbf{S}_1 \cdot \mathbf{S}_2\, f^{-1} = \alpha + \beta\, \mathbf{S}_1 \cdot \mathbf{S}_2, \qquad \beta = \frac{1 + 3\cos^2\theta}{4}, \quad \alpha = \frac{1 - \beta}{4},
\end{equation}
which reduces to $\mathbf{S}_1 \cdot \mathbf{S}_2$ only in the limit $U/|t| \to \infty$.
Table~\ref{table:dimer} gives these quantities for several values of $U/|t|$.

\begin{table}[h!]
	\centering
	\begin{tabular}{ccccc}
		\hline
		$U/|t|$ & $J/|t|$ & $d_U$ & $\langle \mathbf{S}_1\cdot\mathbf{S}_2\rangle_S$ & $\mathrm{Tr}\,P\,\mathbf{S}_1\cdot\mathbf{S}_2 P$ \\
		\hline
		1 & 1.562 & 0.379 & -0.466 & 0.284 \\
		2 & 1.236 & 0.276 & -0.543 & 0.207 \\
		4 & 0.828 & 0.146 & -0.640 & 0.110 \\
		8 & 0.472 & 0.053 & -0.710 & 0.040 \\
		16 & 0.246 & 0.015 & -0.739 & 0.011 \\
		1000 & 0.004 & 0.000 & -0.750 & 0.000 \\
		\hline
	\end{tabular}
	\caption{Hubbard dimer quantities as a function of $U/|t|$: the Heisenberg coupling $J = \Delta$ that reproduces the spectrum exactly, the singlet double occupancy, the singlet spin correlation, and the sum of $\braket{\mathbf{S}_1\cdot\mathbf{S}_2}$ over the four low-energy states. In the Heisenberg model the last three columns are $0$, $-0.75$, and $0$.}
	\label{table:dimer}
\end{table}
\section{CASCI convergence}
\label{appendix:CASCI_conv}

\begin{figure}
	\includegraphics{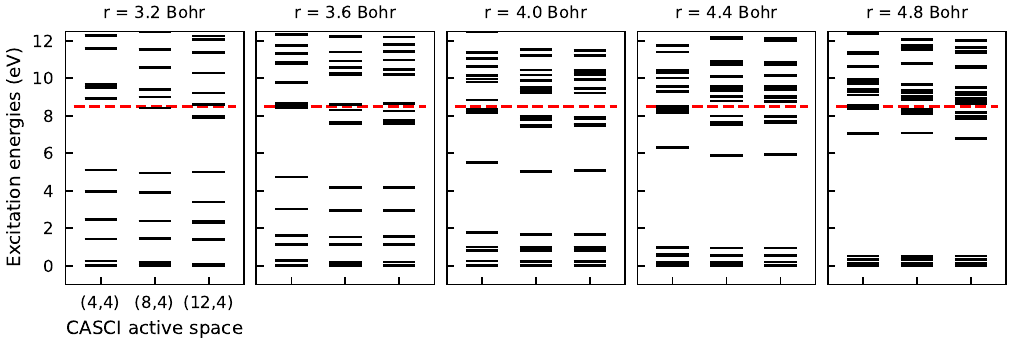}
	\caption{The complete active space convergence of the excitation energies for the 4-atom chain at different atomic spacings. 
		The red-dashed line is the energy cutoff used to select the low-energy excitation.
		The CASCI active space with increasing number of orbitals is shown on the x-axis, corresponding to including 1s-like orbitals, 2s-like orbitals, and 2p-like orbitals.
	}
	\label{fig:ai_convergence}
\end{figure}

Below the 8.5 eV cutoff, the excitation energies change little between the 8- and 12-orbital active spaces for $r \geq 3.6$ Bohr (Fig.~\ref{fig:ai_convergence}).
The largest changes are at $r=3.2$ Bohr, which sets the convergence error quoted in the main text.

\section{1s-like state selection}

\begin{figure}
	\includegraphics{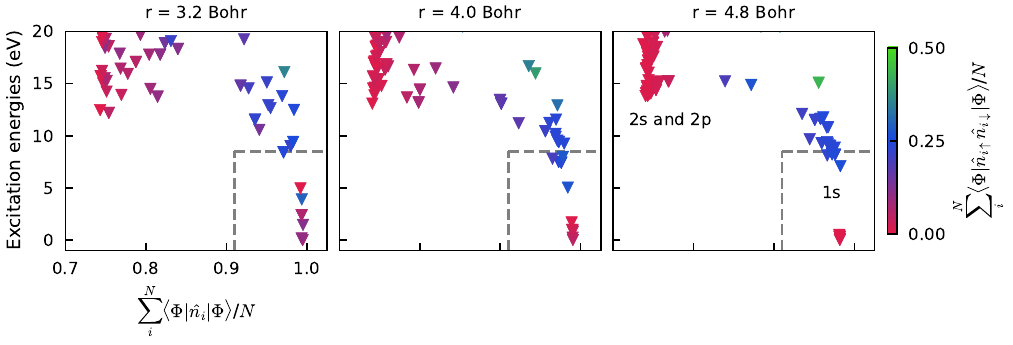}
	\caption{The CASCI(8,(2,2)) spectra for the 4-atom chain plotted by excitation energy and the 1s-like IAO occupancy. Each state is colored by double occupancy in the 1s-like orbitals. The dotted lines correspond to 91\% occupancy and 8.5 eV. 1s-like states are clustered around 100\% occupancy and 2s and 2p-like states have below 85\% occupancy. The selection keeps 1s-like states with some orbital expansion.}
	\label{fig:1s_states}
\end{figure}

The CASCI states fall into two groups by their 1s-like IAO occupancy (Fig.~\ref{fig:1s_states}): states near 100\% occupancy, and states with 2s and 2p character below about 85\%.
The 91\% threshold lies in the gap between the two groups.
Within the 1s-like group, states with larger double occupancy have slightly lower 1s-like occupancy, reflecting the expansion of a doubly occupied orbital, and the threshold retains them.
For the 4-atom chain, every state below 8.5 eV is 1s-like.

\section{Low-energy state selection}

\begin{figure}
	\includegraphics{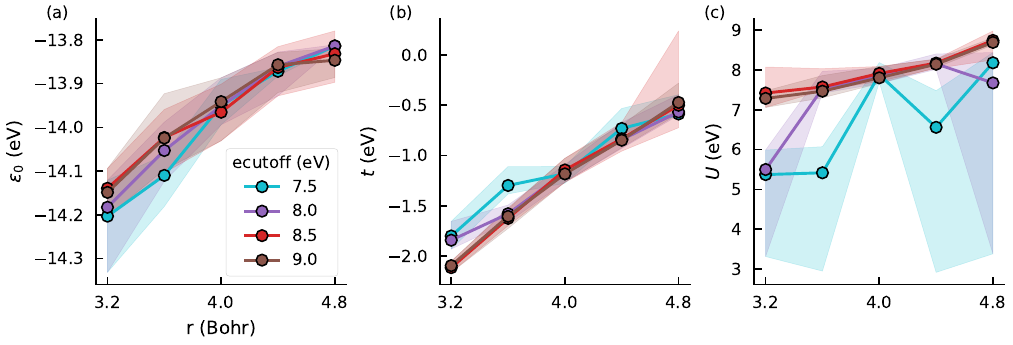}
	\caption{The stabilization of model parameters with larger selection of energy cutoffs of the 4-atom chain spectra.
		(a) constant energy shift, $\varepsilon_0$,
		(b) nearest-neighbor hopping, $t$, 
		(c) on-site Coulomb interaction, $U$.
		Smooth model parameters as a function of atomic spacing happen at a minimum energy cutoff of 8.5 eV.}
	\label{fig:LE_selection}
\end{figure}

\begin{figure}
	\includegraphics{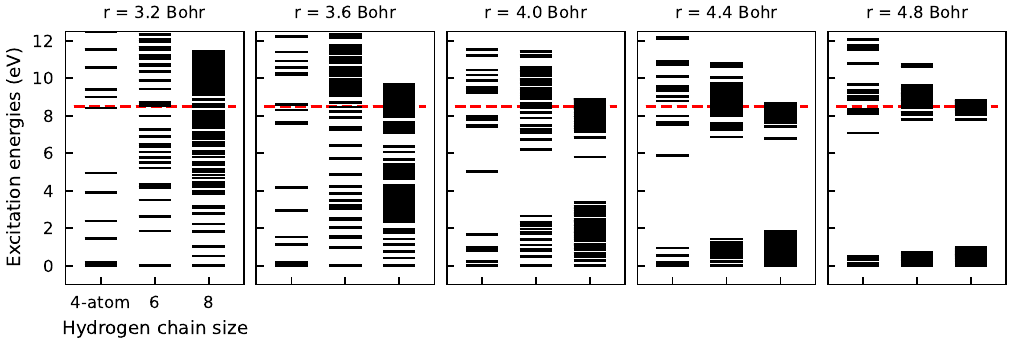}
	\caption{The low-energy space cutoff shown for the 4, 6, and 8-atom chains. 
		The lowest 100, 100, and 150 states of the 4-, 6-, and 8-atom chains for each atomic spacing are shown, with the low-energy space cutoff at 8.5 eV shown by the red dotted line. 
		All spectra have the lowest energy 1s-like charge excitations.}
	\label{fig:LE_selection_ai}
\end{figure}

For every chain size, the 8.5 eV cutoff includes all spin excitations and the lowest charge excitations (Fig.~\ref{fig:LE_selection_ai}).
The number of states below the cutoff grows quickly with chain size, from about 10 for the 4-atom chain to about 100 for the 8-atom chain.

\section{DFT+cRPA convergence}

\begin{table}[h!]
	\centering
	\begin{tabular}{||c c c c||} 
		\hline
		Vacuum (Bohr) & $t$ & $U'$ & $V'_1$ \\ [0.5ex] 
		\hline\hline
		40.0 & -2.270 & 10.877 & 2.315 \\ 
		50.0 & -2.270 & 10.989 & 2.355 \\
		60.0 & -2.270 & 11.063 & 2.383 \\ [1ex] 
		\hline
	\end{tabular}
	\caption{Table of DFT+cRPA parameter convergence with respect to vacuum size.}
	\label{table:crpa_vacuum}
\end{table}

\begin{table}[h!]
	\centering
	\begin{tabular}{||c c c c||} 
		\hline
		Number of bands & $t$ & $U'$ & $V'_1$ \\ [0.5ex] 
		\hline\hline
		50  & -2.270 & 10.989 & 2.355 \\ 
		100 & -2.270 & 10.799 & 2.290 \\
		150 & -2.270 & 10.137 & 1.980 \\
		200 & -2.270 & 10.059 & 1.968 \\ [1ex] 
		\hline
	\end{tabular}
	\caption{Table of DFT+cRPA parameter convergence with respect to the number of bands.}
	\label{table:crpa_nbands}
\end{table}

\begin{table}[h!]
	\centering
	\begin{tabular}{||c c c c||} 
		\hline
		Wave-function cutoff (Ry) & $t$ & $U'$ & $V'_1$ \\ [0.5ex] 
		\hline\hline
		50.0 & -2.270 & 10.137 & 1.980 \\ 
		60.0 & -2.265 & 10.167 & 1.983 \\
		70.0 & -2.262 & 10.187 & 1.984 \\ [1ex] 
		\hline
	\end{tabular}
	\caption{Table of DFT+cRPA parameter convergence with respect to the wave-function cutoff.}
	\label{table:crpa_ecutwfc}
\end{table}

\begin{table}[h!]
	\centering
	\begin{tabular}{||c c c c||} 
		\hline
		Charge-density cutoff (Ry) & $t$ & $U'$ & $V'_1$ \\ [0.5ex] 
		\hline\hline
		160.0 & -2.265 & 10.169 & 1.983 \\ 
		200.0 & -2.265 & 10.167 & 1.983 \\
		240.0 & -2.265 & 10.165 & 1.983 \\ [1ex] 
		\hline
	\end{tabular}
	\caption{Table of DFT+cRPA parameter convergence with respect to the charge-density cutoff.}
	\label{table:crpa_ecutrho}
\end{table}

\begin{table}[h!]
	\centering
	\begin{tabular}{||c c c||} 
		\hline
		Dielectric cutoff (Ry) & $U'$ & $V'_1$ \\ [0.5ex] 
		\hline\hline
		5.0 & 10.186 & 1.986 \\ 
		6.0 & 10.167 & 1.983 \\
		7.0 & 10.145 & 1.975 \\ [1ex] 
		\hline
	\end{tabular}
	\caption{Table of DFT+cRPA parameter convergence with respect to the plane-wave cutoff of the dielectric function.}
	\label{table:crpa_epsecut}
\end{table}

\begin{table}[h!]
	\centering
	\begin{tabular}{||c c c||} 
		\hline
		Green's function delta & $U'$ & $V'_1$ \\ [0.5ex] 
		\hline\hline
		0.010 & 10.167 & 1.983 \\ 
		0.001 & 10.167 & 1.983 \\ [1ex] 
		\hline
	\end{tabular}
	\caption{Table of DFT+cRPA parameter convergence with respect to the Green's function delta.}
	\label{table:crpa_gdelta}
\end{table}

Tables ~\ref{table:crpa_vacuum}-~\ref{table:crpa_gdelta} show the convergence of the DFT+cRPA parameters for the 4-atom chain at $r=3.2$ Bohr.

\section{Loss surface as function of hyperparameters}
\label{appendix:loss_surf_grid}

\begin{figure}
	\includegraphics{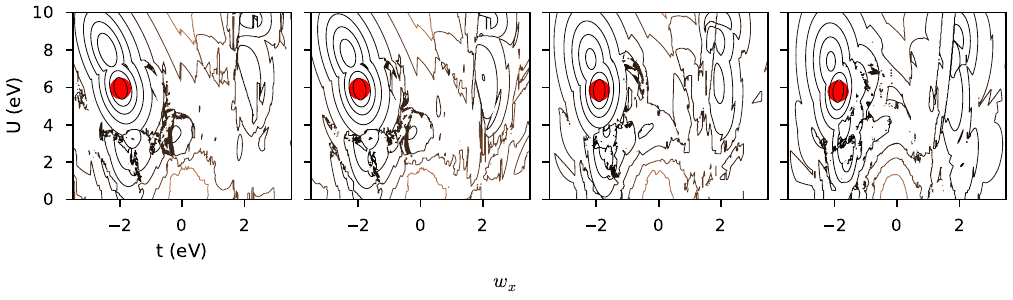}
	\caption{The loss function (Eq.~13) with $\lambda = 0.1$ and $w=0.1$ for a 4-atom hydrogen chain at $r=3.2$ Bohr as a function of $t$ and $U$ for different values of $w_x$.
		$\varepsilon_0$ is optimized for every value of $t$ and $U$.
		The global minima are indicated with a red dot.
		The columns from left to right are increasing values of $w_x$ from: 0, 0.1, 0.5, and 1.}
	\label{fig:contour_wx}
\end{figure}

The global minimum stays near $t \approx -2$ eV and $U \approx 6$ eV for all values of $w_x$, and the basin around it is nearly unchanged (Fig.~\ref{fig:contour_wx}).
At this spacing, the choice of $w_x$ has little effect on the optimal parameters.

\section{Other Pareto fronts}
\label{appendix:pareto}

\begin{figure}
	\includegraphics{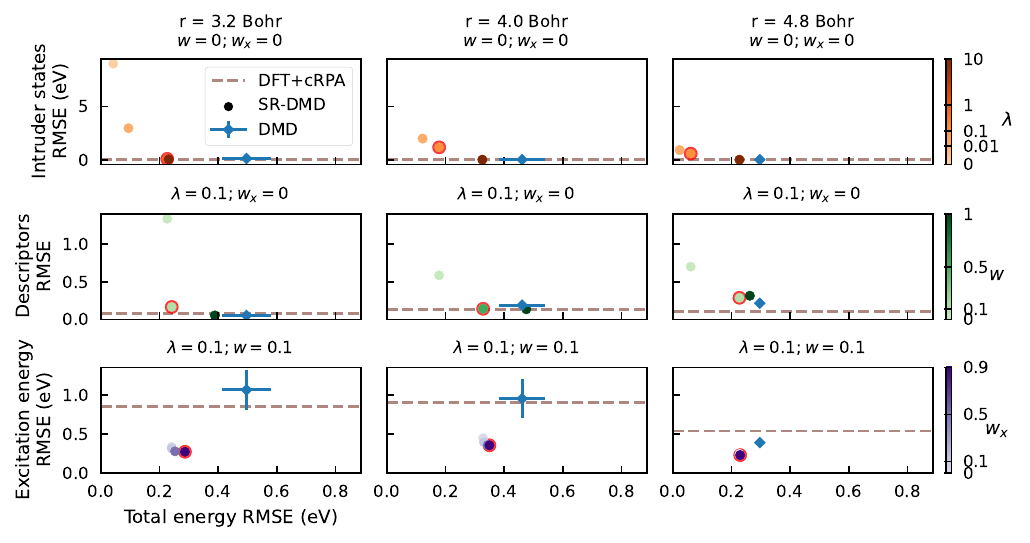}
	\caption{The loss trade-off of different values of hyperparameters in Eq.~13 and Eq.~9 across different downfolding methods for an effective model applied to the 4-atom hydrogen chain.
		A Hubbard model is found using SR-DMD and DMD, while a fully extended Hubbard model is found with DFT+cRPA.
		The chosen SR-DMD hyperparameter value is highlighted with a red outline.
		The columns are different atomic spacing from: 3.2, 4.0, and 4.8 Bohr.
		The first row is the Pareto front between the square root of $L_{\text{TE}}$ and $L_{\text{intruder}}$, starting from only $L_{\text{TE}}$ and incorporating an intruder state penalty with $L_{\text{intruder}}$. 
		The second row is the Pareto front starting from the chosen hyperparameter of the above plot and incorporating descriptor cost $\epsilon_d$. 
		The third row is the Pareto front starting from the ``knee" of the above plot and incorporating excitation energy loss $L_x$.
	}
	\label{fig:pareto_full}
\end{figure}

Fig.~\ref{fig:pareto_full} places the DMD Hubbard models and DFT+cRPA models on the same Pareto fronts as SR-DMD Hubbard models.
DMD has a total energy RMSE one to two times that of SR-DMD, consistent with fitting to the unrenormalized \textit{ab initio} descriptors.
The excitation energy RMSE of DMD is two to four times that of SR-DMD, where the poorer models at r = 3.2 Bohr and r = 4.0 Bohr that have larger total energy RMSE give worse excitation energy RMSE.
DFT+cRPA has no intruder states and a descriptor RMSE as low as or lower than SR-DMD, but its excitation energy RMSE is two to three times larger.
Matching the descriptors therefore does not by itself give an accurate spectrum.
SR-DMD has the lowest total and excitation energy RMSE at all three spacings.

\section{Downfolding model's intruder states and descriptor RMSE}
\label{appendix:intruder_descriptors}

\begin{figure}
	\includegraphics{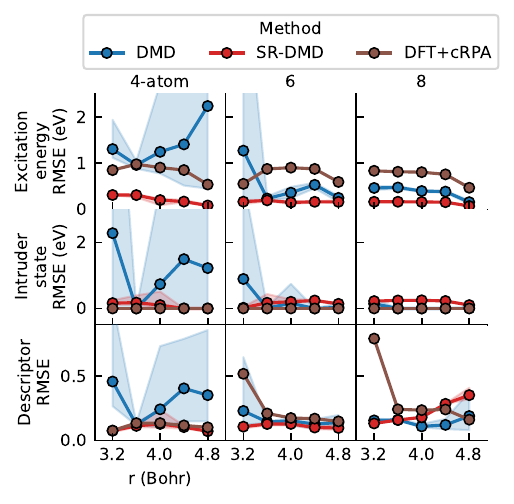}
	\caption{Excitation energy RMSE, intruder state RMSE, and descriptor RMSE of Hubbard+$V_1$ and extended Hubbard models from different methods for the hydrogen chain as a function of atomic spacing.
		The columns show the 4, 6 and 8-atom systems.
		The rows show the excitation energy root mean squared error (RMSE), the intruder state RMSE, and the descriptor RMSE.}
	\label{fig:compare_LI_Ld}
\end{figure}

Fig.~\ref{fig:compare_LI_Ld} separates the intruder state and descriptor errors of each method.
DMD models have the largest intruder state errors for 4-atom chain, where the errors are sometimes 10 times that of SR-DMD.
For the 6- and 8-atom chains, the DMD intruder errors are mostly near zero and the DMD descriptor errors are comparable to those of SR-DMD. 
The larger DMD excitation error likely comes from its parameter values, which DMD fits without descriptor renormalization.
DFT+cRPA models have no intruder states, and their descriptor RMSE is comparable to or lower than that of SR-DMD except at $r=3.2$ Bohr for the 6- and 8-atom chains. 
The DFT+cRPA excitation error therefore also reflects the parameter values.

\end{document}